\documentclass[onecolumn,amsmath,amssymb,pre]{revtex4-2}

\usepackage{graphicx}
\usepackage{color}
\usepackage{dcolumn}
\usepackage{amsmath}
\usepackage{subfigure}

\usepackage{sidecap}
\usepackage{dsfont}

\usepackage{mathrsfs}
\usepackage{amsfonts}
\usepackage{indentfirst}
\usepackage{bm}
\usepackage{tikz}
\usepackage{ORCIDinREVTeX}

\usepackage[colorlinks,citecolor=blue]{hyperref}

\newcommand{\be}{\begin{equation}}
\newcommand{\ee}{\end{equation}}
\newcommand{\bey}{\begin{eqnarray}}
\newcommand{\eey}{\end{eqnarray}}
\newcommand{\bw}{\begin{widetext}}
\newcommand{\ew}{\end{widetext}}

\newcommand{\ra}{\rangle}
\newcommand{\la}{\langle}

\newcommand{\ba}{\begin{array}}
\newcommand{\ea}{\end{array}}
\newcommand{\bi}{\begin{itemize}}
\newcommand{\ei}{\end{itemize}}
\newcommand{\bem}{\begin{enumerate}}
\newcommand{\eem}{\end{enumerate}}

\begin{document}

\title{Quantum chaos and phase space mutual information in kicked top model}

\author{Qian Wang}
\orcid{0000-0002-3937-5657}
\affiliation{Department of Physics, Zhejiang Normal University, Jinhua 321004, China, and\\
CAMTP-Center for Applied Mathematics and Theoretical Physics, University of Maribor, 
Mladinska 3, SI-2000 Maribor, Slovenia}

\begin{abstract}

Characterizing the signatures of quantum chaos in realistic physical systems 
is a problem of fundamental importance in different branches of physics.
However, finding suitable and reliable indicators of
quantum chaos remains an open challenge.
In this work, we employ mutual information to explore the 
signatures of quantum chaos from the perspective of phase space correlations,
verifying that the phase space mutual information 
serves as a faithful witness of quantum chaos.
Focusing on the quenched kicked top model,
we show how the time evolution of the phase 
space mutual information is affected by quantum chaos
and demonstrate that both its short- and late-time 
behaviors can faithfully capture the presence of chaos.
We further show that the phase space mutual information of 
the long-time averaged state is also useful for diagnosing quantum chaos. 
Our findings establish the utility of phase space mutual information 
in the studies of quantum chaos and enhance our understanding of 
the chaotic features in quantum systems.

\end{abstract}

\date{\today}

\maketitle

\section{Introduction}

Quantum chaos plays a crucial role in diverse areas of modern physics, including
high energy physics \cite{Shenker2014,Maldacena2016,Jensen2016}, 
quantum thermodynamics and statistical mechanics \cite{Srednicki1994,Santos2010,DAlessio2016}, 
and condensed matter physics \cite{Rahul2015,Dmitry2019,Jan2020}.
However, a precise and universal definition of quantum chaos is still lacking.
Unlike the classical case, where chaos is unambiguously characterized by 
exponential divergence between two nearby 
trajectories in phase space \cite{Lichtenberg2013}, 
unitary quantum evolution implies that there 
is no quantum analogue of classical chaos.
Hence, the study of quantum chaos is mainly focused on understanding
the properties of quantum systems whose classical counterparts are chaotic.
In this context, an important question is how to unveil the 
signatures of quantum chaos \cite{Haake2019}. 

Several probes have been proposed to capture the signatures of 
quantum chaos from both static and dynamical perspectives.
It is known that the spectral and eigenvector statistics in quantum chaotic systems 
are distinct from those in integrable systems 
\cite{Casati1980,Bohigas1984,Zyczkowski1990,BerryM1977,Atas2013}.  
In addition, the quantum chaotic systems also exhibit unique dynamical behaviors 
that can be detected by various dynamical measures, 
such as the quantum Loschmidt echo (or quantum fidelity) 
\cite{Peres1984,Jalabert2001,Gorin2006,Mata2026}, 
different entropy measures \cite{Slomc1994,Alicki1996,WangX2004,Sreeram2023},
Krylov complexity
\cite{Mata2026,Parker2019,Balasub2022,Hashimoto2023,Baggioli2025,Rabinovici2025}, 
and out-of-time-ordered correlators 
\cite{Mata2026,Maldacena2016,Rozenbaum2017,Mata2018,Mata2023,Plodzien2025}.
These approaches have been widely employed and allow us to reveal
complementary aspects of quantum chaos. 
However, in practical applications, they are either difficult to calculate 
or limited in their ability to identify quantum chaos.   
On the other hand, several recent works have established
that the phase space mutual information is useful for 
studying properties of quantum systems 
\cite{Stefan2021,Salazar2023,KWPark2025,Romera2026}.
In particular, it enables us to uncover nontrivial internal 
correlations within phase space \cite{KWPark2025}.
As quantum chaos can strongly affect the features of phase space,
a natural question arises: whether the phase space mutual information 
can be used to diagnose quantum chaos. 

In this work, we address this question by performing a 
detailed investigation of the effects of quantum chaos on the behavior
of the phase space mutual information in the quantum kicked top model.
By employing the sudden quench protocol, we focus on the dynamics of 
the phase space mutual information and demonstrate how to
detect the presence of chaos through its short- and late-time behaviors,
as well as its fluctuations with respect to initial conditions.
We further show that the phase space mutual information
defined in terms of the long-time averaged state also behaves as 
a reliable indicator of quantum chaos.
Our results confirm the ability of phase space mutual information to
diagnose quantum chaos and provide more 
insights into the chaotic features of quantum systems.

The remainder of the article is organized as follows. 
In Sec.~\ref{Second}, we introduce the phase space mutual information
and basic properties of the physical model under study.
Results for the phase space mutual information defined 
in terms of the time-evolved and long-time averaged states 
are reported and discussed in Sec.~\ref{Third}.
Finally, we draw our conclusions and outline 
possible extensions of the present work in Sec.~\ref{Fourth}.

\section{Theoretical framework and physical model} \label{Second}

\subsection{Phase space mutual information} \label{SecdA}

Mutual information quantifies the information 
shared between different variables \cite{Cover1999} and has been
extensively studied in various branches of physics,
including quantum metrology \cite{Gorecki2025}, 
quantum information \cite{Vedral2002,Touil2020}, 
and quantum phase transitions \cite{Alcaraz2013,Tomasi2017,DongJ2021}.
For two random variables $X$ and $Y$, the mutual information is defined as
\be
  I(X;Y)=\int p(x,y)\ln\left[\frac{p(x,y)}{p_X(x)p_Y(y)}\right]dxdy,
\ee
where $p(x,y)$ is the joint probability density function of $X$ and $Y$,
and $p_X(x)$ and $p_Y(y)$ are the corresponding marginal densities.
The phase space mutual information is then
obtained by applying this definition to a given phase space distribution. 

To this end, let $\Omega$ be the phase space of a given system, 
with variables $(p, q)$ and measure $\omega(p,q)$.
A quantum state $\rho$ on the phase space $\Omega$ can be represented 
by several phase-space distribution functions \cite{Cahill1969,Leonhardt2005}. 
Among them, the Wigner function \cite{Wigner1932,Hillery1984} is the most well-known 
and has been widely applied in numerous studies 
\cite{Berry1977,Moyal1949,Zachos2005,Kenfack2004,Albarelli2018,Chabaud2021}.
However, the negativity of the Wigner function gives rise to a fundamental question 
regarding the definition of the phase space mutual information.   
In this work, we address this issue by defining the phase space mutual information 
in terms of the Husimi function \cite{Husimi1940,Lee1995}.

As the Gaussian smoothing of the Wigner function \cite{Husimi1940}, the 
Husimi function is a non-negative phase space distribution.
This has led to a wide application of the Husimi function to 
understanding a variety of phenomena in quantum systems,
such as quantum chaos and thermalization 
\cite{LeeSB1993,Arranz2013,Magnani2016,Arranz2019,QianW2023,Liang2024,Altland2012},
different kinds of quantum criticality
\cite{Aulbach2004,Romera2012,Calixto2018,QianW2021,Nader2021},
and phase space localization 
\cite{Sven2001,Sugita2003,Batistic2013,Batistic2019,QianW2020,Villasenor2021,
Cameo2022,Lozej2022,Gango2025}.
The Husimi function of a quantum state $\rho$ 
on the phase space $\Omega$ is given by
\be\label{HsfQ}
   Q(p,q)=\la\xi(p,q)|\rho|\xi(p,q)\ra,
\ee
where $\{|\xi(p,q)\ra\}$ is a complete set of coherent states.
Since the coherent states satisfy the closure relation 
$\int_\Omega|\xi(p,q)\ra\la\xi(p,q)|d\omega(p,q)=1$,
the Husimi function can be normalized according to 
$\int_\Omega Q(p,q) d\omega(p,q)=1$.
The Husimi function provides a powerful tool for visualizing and
characterizing the complex features of a quantum state 
\cite{Sugita2002,Varga2003,Tavera2025,Tang2025}.
However, a more detailed analysis of the structure of a quantum 
state requires us to consider the marginals of the Husimi function.  

The marginals of $Q(p,q)$ in Eq.~(\ref{HsfQ}) are defined by
\be \label{MgHsf}
  Q(q)=\int_{\Omega_p}Q(p,q)d\omega(p),\ 
  Q(p)=\int_{\Omega_q}Q(p,q)d\omega(q),
\ee
where $\Omega_a\ (a=p,q)$ denotes $a$-space with measure $\omega(a)$.
The normalization condition of $Q(p,q)$ ensures that $Q(a)$ 
can be normalized as $\int_{\Omega_a}Q(a)d\omega(a)=1$.
Here, it is worth pointing out that $Q(p)$ and $Q(q)$
are not the momentum and position space densities.
This is in contrast to the Wigner function, whose marginals 
are the position and momentum space densities.
As a result, the Husimi function $Q(p,q)$ 
is not a true probability distribution in phase space.  

The phase space mutual information defined in terms of the Husimi function
is therefore given by \cite{Salazar2023,Stefan2021}
\be \label{PsMI}
   I_Q=\int_\Omega Q(p,q)\ln\left[\frac{Q(p,q)}{Q(p)Q(q)}\right]d\omega(p,q)
          =S_Q^p+S_Q^q-S_Q,
\ee
where
\be
   S_Q=-\int_\Omega Q(p,q)\ln[Q(p,q)]d\omega(p,q),\ 
   S_Q^a=-\int_{\Omega_a}Q(a)\ln[Q(a)]d\omega(a),
\ee 
are the Shannon (or Wehrl) entropies \cite{Wehrl1978} of $Q(p,q)$ and its marginals 
$Q(a)\ (a=p,q)$, respectively.
Here, the definition of marginals in (\ref{MgHsf}) has been 
employed to obtain the final equality in (\ref{PsMI}).
The expression for $I_Q$ also allows us to interpret it as 
a relative entropy between $Q(p,q)$ and 
the product of its marginals. 
In this sense, $I_Q$ reflects the degree of separability of $Q(p,q)$ and, 
therefore, quantifies the correlations between the phase space variables.
Moreover, the entropic uncertainty relation 
$S_Q^p+S_Q^q\geq S_Q$ \cite{Stefan2021,Grabowski1984} results in
$I_Q\geq0$, with equality holding when $Q(p,q)$ 
is separable, namely $Q(p,q)=Q(p)Q(q)$.
It is important to note that separability here refers solely to the factorization of the
Husimi function, rather than the factorization of the Hilbert space. 

 \begin{figure}
  \includegraphics[width=\textwidth]{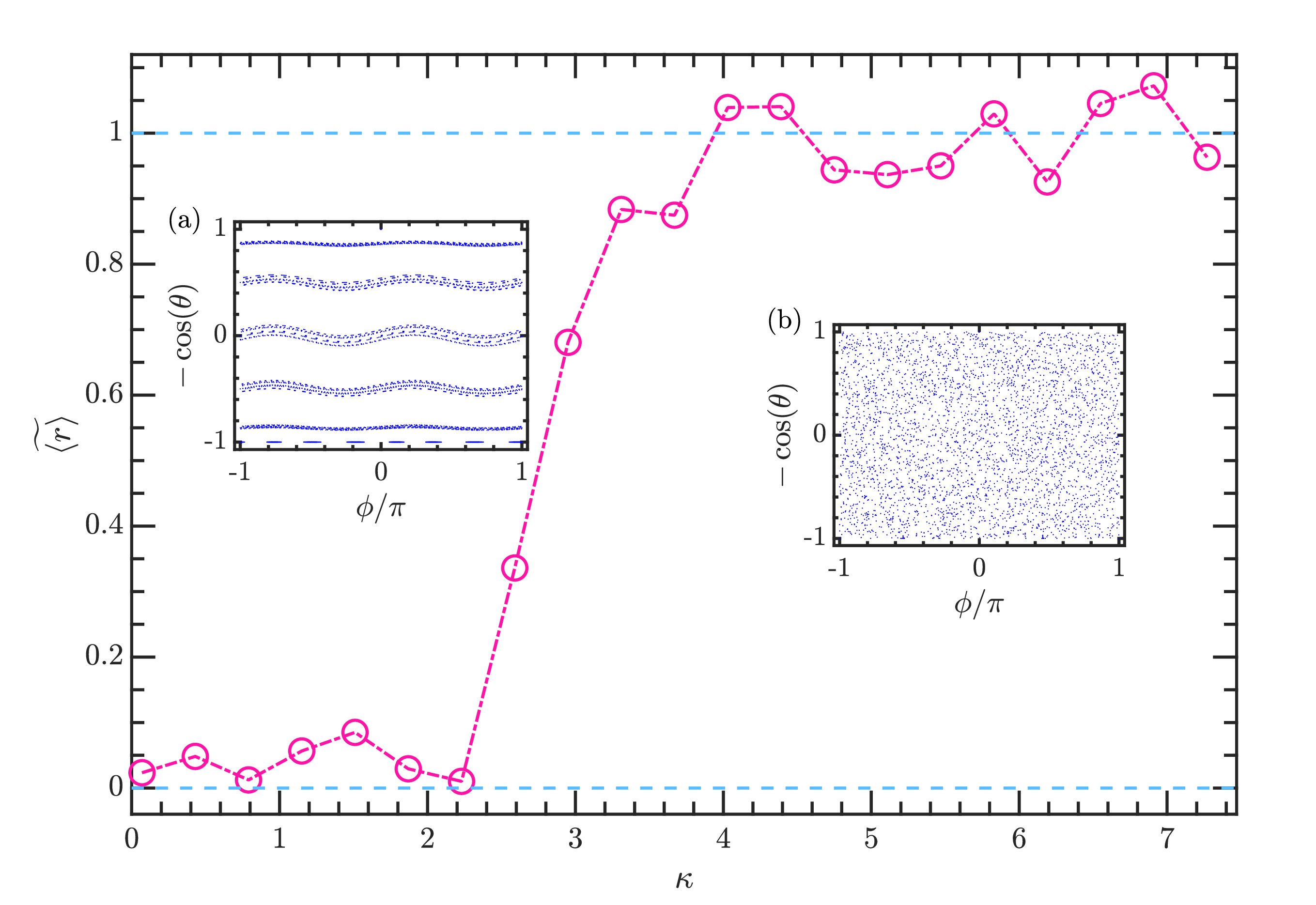}
  \caption{Rescaled average gap ratio $\widetilde{\la r\ra}$ 
  in (\ref{Regr}) as a function of $\kappa$ for the system with size $N=5000$.
  The bottom and upper horizontal dashed lines 
  denote $\widetilde{\la r\ra}=1$ and $0$, respectively.
  Insets: Classical phase space portraits of the KT model for 
  $\kappa=0.2$ (a) and $\kappa=7$ (b).
  The insets are obtained by evolving $56$ initial conditions with $100$ kicks. 
  Other parameter: $p=7\pi/13$.}
  \label{QCchaos}
 \end{figure}

The phase space mutual information has been used as a 
probe of quantum phase transitions \cite{Romera2026}
and as an entanglement witness for pure states \cite{Stefan2021}.
It is also helpful for understanding the 
uncertainty properties in quantum systems \cite{Salazar2023}
and the nontrivial internal structure encoded in
the phase space representation of the eigenstates \cite{KWPark2025}.
However, whether it can be utilized to characterize the signatures 
of quantum chaos remains unknown.
The aim of the present work is to address this question 
in the quantum kicked top model, which is a prototypical model 
in studies of quantum chaos \cite{Haake1987,Haake2019} and 
has been experimentally realized in several platforms
\cite{Chaudhury2009,Neill2016,Krithika2019}.

\subsection{Kicked top model}

The quantum kicked top (KT) model is a periodically driven system 
described by the Hamiltonian \cite{Haake1987,Haake2019} 
\be \label{KTH}
   H(\kappa)=pJ_z+\frac{\kappa}{N}J_x^2\sum_{n=-\infty}^{+\infty}\delta(t-n),
\ee
where $J_\alpha=\sum_i\sigma_\alpha^{(i)}/2$ with $\alpha=x,y,z$ are the collective spin operators 
obeying the standard commutation relations of angular momentum,
$N$ is the total number of the spins, while the parameters $p$ and $\kappa$
denote the strength of the field along $z$ axis and periodic $\delta$ kicks, respectively.
As the operator $\mathbf{J}^2=J_x^2+J_y^2+J_z^2$ with eigenvalue $j(j+1)$ commutes with
Hamiltonian (\ref{KTH}), the magnitude $j$ of angular momentum is a conserved quantity. 
Moreover, the conservation of the parity $\Pi=e^{i\pi(j+J_z)}$ enables us 
to decompose the Hilbert space into even- and odd-parity subspaces.
We therefore restrict our studies in the sector with $j=N/2$ and even-parity, 
resulting in the dimension of the Hilbert space $\mathcal{D}=j+1=N/2+1$. 
The Dicke states, $\{|j,m\ra\}$ with $m=-j,-j+1,\ldots,j$, have been employed along our studies.    
We also set $\hbar=1$ throughout of this work.

As the Hamiltonian (\ref{KTH}) is periodic, the dynamics of the KT model is 
governed by the Floquet operator, which is defined as the evolution operator 
between two successive kicks and is expressed by
\be \label{FloquetH}
   U_F(\kappa)=\exp\left[-i\frac{\kappa}{N}J_x^2\right]\exp(-ipJ_z).
\ee
The matrix elements of $U_F$ in the Dicke states are given by
\be
  [U_F(\kappa)]_{mn}=\la j,m|U_F(\kappa)|j,n\ra=\mathscr{M}^{(x)}_{mn}\exp(-ipn),
\ee
where $\mathscr{M}^{(x)}_{mn}=\la m|e^{-i\kappa J_x^2/N}|n\ra
=\sum_{k_x}e^{-i\kappa k_x^2/N}\la m|k_x\ra\la k_x|n\ra$
with $k_x$ satisfying $J_x|k_x\ra=k_x|k_x\ra$.
The properties of the KT model are determined by its quasienergies 
which are obtained through the eigenvalue equation of $U_F$,
\be
   U_F(\kappa)|\alpha_k\ra=e^{i\alpha_k}|\alpha_k\ra,
\ee 
with $\alpha_k$ ($|\alpha_k\ra$) being the $k$th quasiphase (eigenstate) of the Floquet operator.

A prominent feature of the quantum KT model is the onset of 
chaos with increasing $\kappa$ \cite{Haake2019,Ariano1992,Fox1994}.
This is captured by the rescaled averaged gap ratio \cite{Lydzba2022,Arias2021,QianW2023}
\be \label{Regr}
   \widetilde{\la r\ra}=\frac{|\la r\ra-\la r\ra_P|}{\la r\ra_{COE}-\la r\ra_P},
\ee 
where $\la r\ra$ is the average of gap ratios 
$r_k=\mathrm{min}(d_k,d_{k-1})/\mathrm{max}(d_k,d_{k-1})$ with
$d_k=\alpha_{k+1}-\alpha_k$ being the gaps between 
two consecutive levels \cite{Oganesyan2007,Atas2013}.
Here, $\la r\ra_P\approx 0.39$ and $\la r\ra_{COE}\approx0.53$   
are respectively the averaged gap ratios for systems with Poisson and circular 
orthogonal ensemble (COE) level statistics
\cite{Atas2013,Alessio2014,Ponte2015,Giraud2022}.
It is well-known that $\la r\ra=\la r\ra_P$ for the integrable systems, while
it takes the value of $\la r\ra_{COE}$ for the Floquet operator 
in chaotic systems \cite{Atas2013,Giraud2022}. 
As a result, we have  $\widetilde{\la r\ra}\in[0,1]$ with $\widetilde{\la r\ra}=0$ 
and $1$ corresponding to integrable and chaotic dynamics, respectively.

The variation of $\widetilde{\la r\ra}$ as a function of $\kappa$ 
is plotted in Fig.~\ref{QCchaos} for $N=5000$.
We see that $\widetilde{\la r\ra}$ undergoes a rapid growth from vanishingly small value 
for $\kappa\lesssim2$ to the value around $1$ for $\kappa\gtrsim4$,
verifying the occurrence of integrability-to-chaos transition with increasing $\kappa$.
Moreover, the upturn behavior in $\widetilde{\la r\ra}$ around $\kappa\approx2$ can be 
identified as the emergence of chaos.

The observed chaotic feature in quantum KT model is rooted 
from its classical counterpart. 
To see this, we consider the phase space portrait of the classical dynamics, 
which is governed by the map\cite{Piga2019,Arias2021,QianW2023} 
\be \label{CKT}
   \mathbf{X}_{n+1}=\mathcal{R}_c\mathbf{X}_n.
\ee
Here, $\mathbf{X}=(X,Y,Z)=\la\mathbf{J}\ra/j$ are the classical variables and
\be
 \mathcal{R}_c=
 \begin{pmatrix}
   &\cos p   &  -\sin p   &  0  \\
   &  \sin p\cos\Upsilon_n  &  \cos p\cos\Upsilon_n   &  -\sin\Upsilon_n \\
   & \sin p\sin\Upsilon_n  & \cos p\sin\Upsilon_n &   \cos\Upsilon_n  
  \end{pmatrix},
\ee
with $\Upsilon_n=\kappa(X_n\cos p-Y_n\sin p)$.
The conservation of $\mathbf{J}^2$ leads to $X^2+Y^2+Z^2=1$.
This enables us to parameterize $(X,Y,Z)$ as
$X=\sin\theta\cos\phi, Y=\sin\theta\sin\phi$, and $Z=\cos\theta$, 
where $\theta$ and $\phi$ are the azimuthal and polar angles, respectively.
Hence, the classical canonical variables are given by
$\phi=\arctan(Y/X)\in[-\pi,\pi]$ and $-\cos\theta\in[-1,1]$. 

In Figs.~\ref{QCchaos}(a) and \ref{QCchaos}(b), we plot the classical phase 
portraits for $\kappa=0.2$ and $\kappa=7$ cases.
We can see that the classical phase space exhibits
a regular pattern at small $\kappa$, while it is fully covered 
by randomly scattered points for larger $\kappa$.
The observed variation of the phase space feature
confirms the transition to chaos with increasing $\kappa$
and in agreement with the behavior of $\widetilde{\la r\ra}$.

 \begin{figure}
  \includegraphics[width=\textwidth]{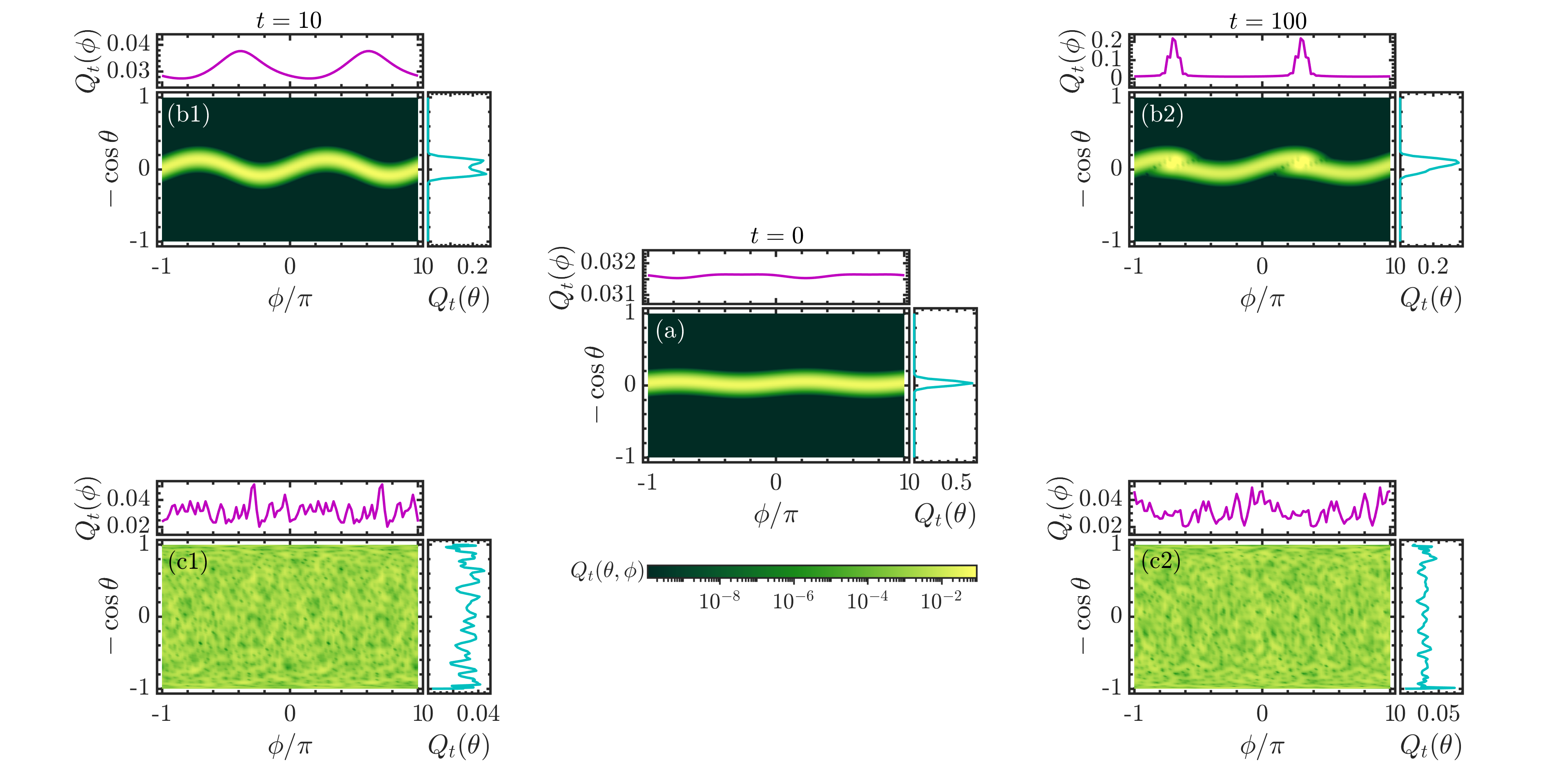}
  \caption{Snapshots of the Husimi function $Q_t(\theta,\phi)$ in (\ref{Hsf})
  of an initial state $|\alpha_k^{(i)}\ra$ with $\alpha_k^{(i)}=-1.8765$ (a)
  at different times $t$ for $\kappa_f=0.3$ (b1-b2) 
  and $\kappa_f=7.1$ (c1-c2).
  Other parameters: $\kappa_i=0.1$, $p=7\pi/13$ and the system size $N=1000$.}
  \label{TimeQ}
 \end{figure}

As a final remark of this section, we would like to point out that our main results in this work
are independent of the $p$ value, even though the degree of chaos 
varies with the value of $p$ \cite{WangR2021}.
We therefore fix $p=7\pi/13$ throughout this work.

\section{Results and Discussions} \label{Third}

To explore the connections between the phase space mutual information
and quantum chaos, we consider the sudden quench process.
Specifically, we initialize the system in $k$th eigenstate with eigenphase $\alpha_k$, 
$\rho_i=|\alpha_{k}^{(i)}\ra\la\alpha_{k}^{(i)}|$, 
of $H(\kappa)$ at initial value $\kappa_i$ and we suddenly change the latter
to a value $\kappa_f>\kappa_i$ at $t=0$.  
The system then evolves under the post-quenched Hamiltonian $H(\kappa_f)$ and
the state at time $t$ is $\rho_t=U_F^{t}(\kappa_f)\rho_i U_F^{\dag t}(\kappa_f)$
with $U_F(\kappa_f)$ being the Floquent operator (\ref{FloquetH}).
It is directly to find that the Husimi function of $\rho_t$ is given by
\be \label{Hsf}
   Q_t(\theta,\phi)=\mathrm{tr}(\rho_c\rho_t)
                 =|\la\theta,\phi|U_F^{t}(\kappa_f)|\alpha_k^{(i)}\ra|^2
                 =\left|\sum_n\la\theta,\phi|\alpha_n^{(f)}\ra
                    \la\alpha_n^{(f)}|\alpha_k^{(i)}\ra e^{it\alpha_k^{(f)}}\right|^2,
\ee
where $|\theta,\phi\ra=\exp[i\theta(J_x\sin\phi-J_y\cos\phi)]|j,j\ra$ are the
generalized $\mathrm{SU}(2)$ spin coherent states 
\cite{ZhangW1990,Gazeau2009} and
$|\alpha_n^{(f)}\ra$ is the $n$th eigenstate of 
$U_F(\kappa_f)$ with eigenphase $\alpha_n^{(f)}$. 
Notice that $Q_t(\theta,\phi)$ satisfies 
$(N+1)\int d\theta d\phi Q_t(\theta,\phi)\sin\theta/4\pi=1$,
suggesting $d\omega(\theta,\phi)=(N+1)\sin\theta d\theta d\phi/4\pi$.
This allows us to define the marginal distributions of $Q_t(\theta,\phi)$ as
\be \label{MHs}
  Q_t(\theta)=\int_{\Omega_\phi} d\omega(\phi) Q_t(\theta,\phi),\ 
  Q_t(\phi)=\int_{\Omega_\theta} d\omega(\theta) Q_t(\theta,\phi),
\ee
where $\Omega_\phi\ (\Omega_\theta)$ denotes the reduced $\phi\ (\theta)$ space and
$d\omega(\phi)=\sqrt{N+1}d\phi/(2\pi)\ [d\omega(\theta)=\sqrt{N+1}\sin\theta d\theta/2]$.
Consequently, the marginal distributions in (\ref{MHs}) are normalized as
$\int_{\Omega_a}d\omega(a) Q_t(a)=1$ with $a=\theta, \phi$.

 \begin{figure}
  \includegraphics[width=\textwidth]{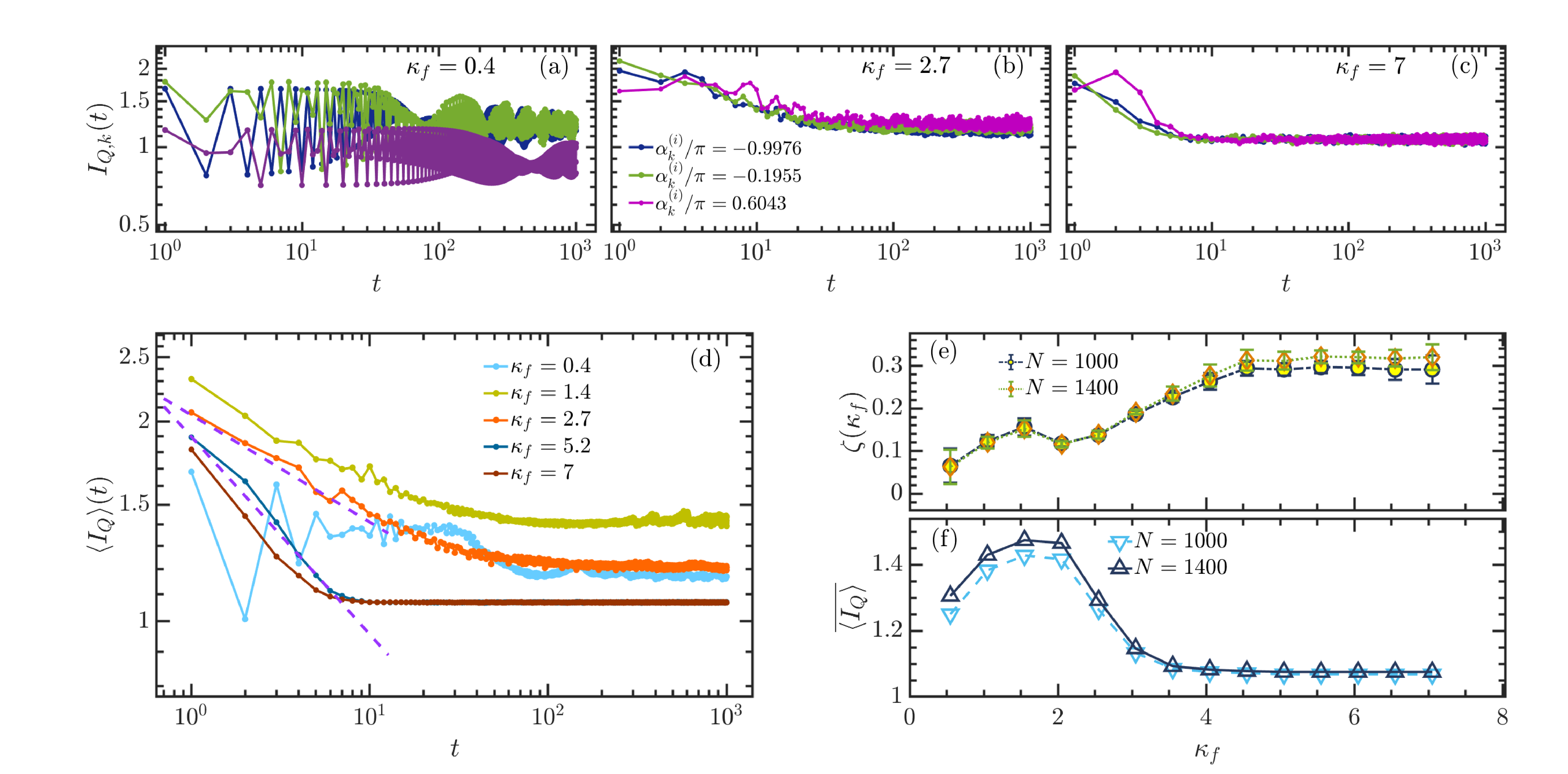}
  \caption{(a)-(c): Time evolution of $I_{Q,k}$ in (\ref{Mufk})
  for different initial states (see the legend in panel (b)) 
  with $\kappa_f=0.4$ (a), $\kappa_f=2.7$ (b), and $\kappa_f=7$ (c).
  (d) Initial state averaged mutual information $\la I_Q\ra(t)$ in (\ref{AvgMf}) 
  as a function of $t$ for several $\kappa_f$ values.
  The short-time behavior of $\la I_Q\ra(t)$ can be well captured by a power law decay 
  of the form $\la I_Q\ra(t)\propto t^{-\zeta(\kappa_f)}$ with $\kappa_f$ dependent
  exponent (see the dashed lines in the same panel). 
  (e) Variation of $\zeta(\kappa_f)$ with increasing $\kappa_f$ for different system sizes.
  Each $\zeta(\kappa_f)$ denotes the mean value of a set of exponent 
  $\{\zeta_{\tau_i}(\kappa_f)\}$, which is obtained by the power law fitting
  in the time window $t\in[1,\tau_i]$ with $\tau_i=3,4,5,6,7$.
  Error bars correspond to one standard deviation from the mean. 
  (f) Long-time averaged $\la I_Q\ra(t)$, $\overline{\la I_Q\ra}$ in (\ref{TavgMf}), 
  as a function of $\kappa_f$ for different system sizes. 
  Other parameters: $\kappa_i=0.1$, $p=7\pi/13$ and the system size in panels
  (a)-(d) is $N=1000$.}
  \label{TimeMf}
 \end{figure}

The Husimi function $Q_t(\theta,\phi)$ and its 
marginals of an initial state 
for several $\kappa_f$ values at different times with 
$\kappa_i=0.1$ are shown in Fig.~\ref{TimeQ}.
For the regular dynamics of $\kappa_f=0.3$, the initial state exhibits a slow dispersion
in the phase space and it takes a long time to reach the final steady state,
as seen in panels (b1-b2) of Fig.~\ref{TimeQ}. 
One can also clearly observe that the degree of localization of the initial state in phase space
is almost unaffected by the regular dynamics. 
However, the presence of chaos leaves strong imprint on the phase space 
evolution behaviors of the initial state.
As shown in panels (c1-c2) of Fig.~\ref{TimeQ},
the initial state undergoes a rapid spreading in phase space
for the fully chaotic dynamics.
In particular, the underlying chaotic dynamics leads to the initial state evolving into
a state that is almost uniformly distributed in phase space. 

The distinct evolution behaviors of
$Q_t(\theta,\phi)$ and $Q_t(a)\ (a=\theta,\phi)$
with respect to the regular and chaotic dynamics indicate 
that the transition to chaos has strong impact on the 
phase space correlation between angular variables $\theta$ and $\phi$.
This means that the time dependence of the correlation between $\theta$ and $\phi$ 
could shed light on the dynamical signatures of quantum chaos.
To clarify this point, we focus on the time evolution of the phase space mutual information
of the initial $k$th eigenstate
\be \label{Mufk}
    I_{Q,k}(t)=S_{Q,k}^\theta(t)+S_{Q,k}^\phi(t)-S_{Q,k}(t),
\ee
where $S_{Q,k}(t)=$ and $S_{Q,k}^a(t) \ (a=\theta,\phi)$
are, respectively, the Shannon entropies of the Husimi function and its marginals
of the initial $k$th eigenstate.

In Figs.~\ref{TimeMf}(a)-\ref{TimeMf}(c), we show how $I_{Q,k}(t)$ evolves with increasing
$t$ for several $\kappa_f$ values with different initial states.
The dramatic change in the behavior of $I_{Q,k}(t)$ 
with increasing $\kappa_f$ is clearly visible.
In the regular regime with $\kappa_f=0.4$, as illustrated in Fig.~\ref{TimeMf}(a), 
$I_{Q,k}(t)$ oscillates around a value that is slowly decreased with increasing time.
This is in agreement with the robust feature of the Husimi function 
observed in Figs.~\ref{TimeQ}(b1)-\ref{TimeQ}(b2).  
Moreover, the very slow decay exhibited by $I_{Q,k}$ reflects the 
confinement effect of the classical regular structure on 
the phase space spreading process of a quantum state.
However, as the degree of spreading of an initial state depends on the 
features of the regular regions that the initial state is located,  
one can expect that the evolution of $I_{Q,k}(t)$ should exhibit
a strong dependence on the choice of the initial state.   
This is indeed what we see in Fig.~\ref{TimeMf}(a),
where different initial states are clearly resulted in different behaviors of $I_{Q,k}(t)$.

 \begin{figure}
  \includegraphics[width=\textwidth]{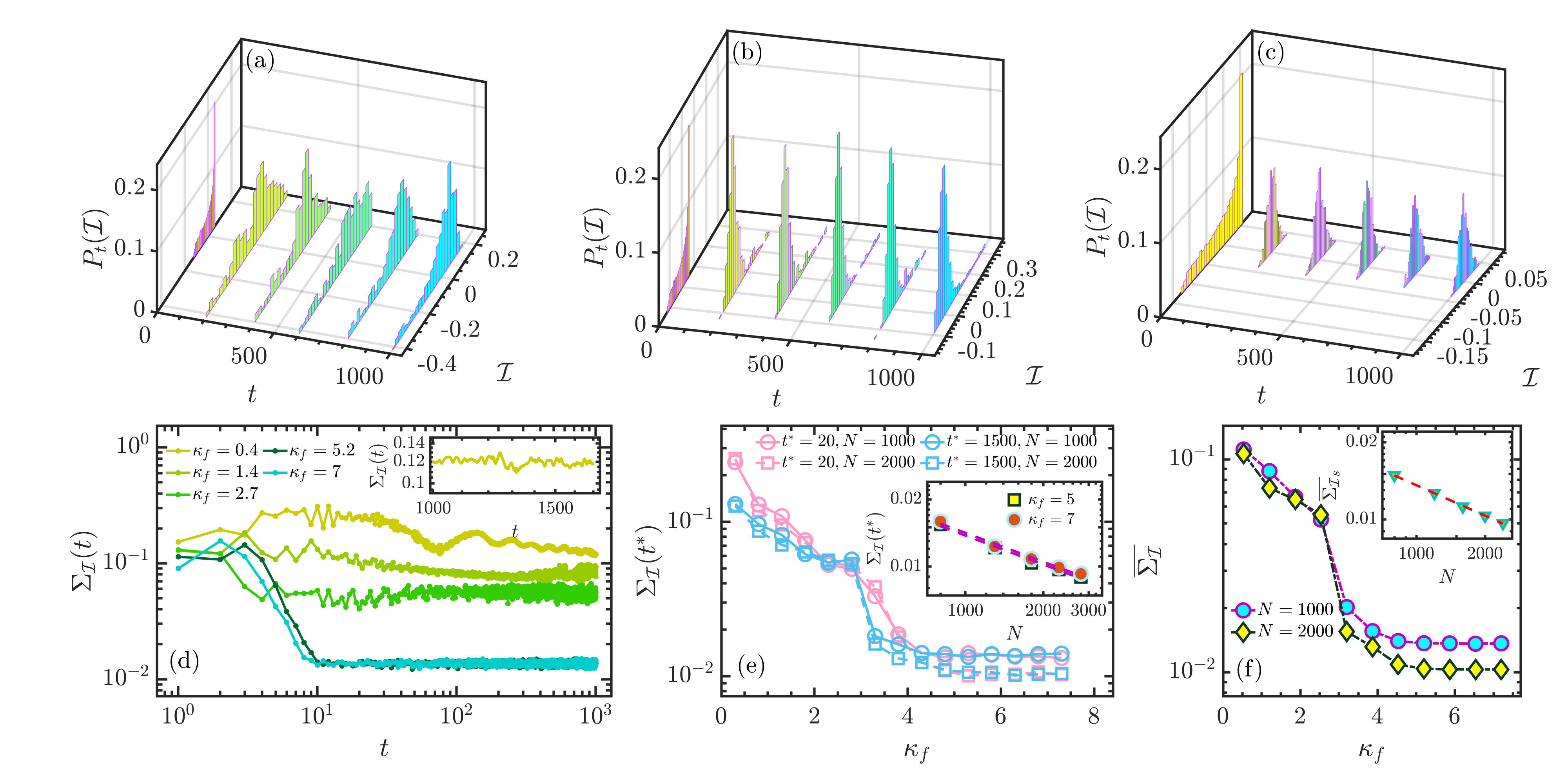}
  \caption{(a)-(c): Probability distribution $P_t(\mathcal{I})$ in (\ref{PtMf})
  at different times for  $\kappa_f=0.4$ (a), $\kappa_f=2.7$ (b), 
  and $\kappa_f=7$ (c) with system size $N=1000$.
  (d) Variance of $P_t(\mathcal{I})$, $\Sigma_\mathcal{I}(t)$ in (\ref{SgmP}),  
  as a function of $t$ for several $\kappa_f$ values.
  The inset plots the long-time saturation behavior of $\Sigma_\mathcal{I}(t)$ 
  for the case of $\kappa_f=0.4$. 
  (e) $\Sigma_\mathcal{I}(t)$ at $t=t^\ast$ as a function of $\kappa_f$ for 
  different $t^\ast$ values and system sizes.
  Inset: $\Sigma_\mathcal{I}(t^\ast)$ with $t^\ast=500$ as a
  function of $N$ for different $\kappa_f$ values. 
  The dashed lines denote the best fit of the form 
  $\Sigma_\mathcal{I}(t^\ast)\sim N^{-\nu}$ with $\nu\simeq0.4$, 
  irrespective to $\kappa_f$ value.
  (f) Long-time averaged $\Sigma_\mathcal{I}(t)$, 
  $\overline{\Sigma_\mathcal{I}}$ in (\ref{TavSgm}), 
  as a function of $\kappa_f$ for different system sizes. 
  Inset: $\overline{\Sigma_\mathcal{I}}_s$ as a function of $N$ for the case of $\kappa_f=6.7$.
  Dashed line shows power decay of the form $\overline{\Sigma_\mathcal{I}}_s\sim N^{-\eta}$ 
  with $\eta\simeq0.4$.
  Other parameters: $\kappa_i=0.1$, $p=7\pi/13$.}
  \label{PdfWd}
 \end{figure}

Increasing $\kappa_f$ leads to an increase of the degree of chaos, resulting in 
the presence of irregular pattern in the behavior of
$I_{Q,k}(t)$, as demonstrated in Fig.~\ref{TimeMf}(b).
We also see that $I_{Q,k}(t)$ decays with time until it irregular 
oscillates around a saturation value that
is almost independent of the initial state.
These observed features of $I_{Q,k}(t)$ can be attributed to the 
presence of chaotic eigenstates, which are supported 
in the chaotic sea of the phase space.
The chaotic eigenstates could undergo a fast phase space spreading due to
the underlying classical chaotic dynamics.
This means that the Husimi function of the chaotic eigenstates would evolve rapidly
into an almost uniform distribution with small fluctuations in chaotic sea,
resulting in the behaviors exhibited by Fig.~\ref{TimeMf}(b).
However, as the mixed-type systems (e.~g.~ $\kappa_f=2.7$ case) 
have an intricate hierarchical structure in their phase space \cite{Lichtenberg2013}, 
the time evolution $I_{Q,k}(t)$ still varies with respect to the choice of initial states.

For the fully chaotic case of $\kappa_f=7$, as shown in Fig.~\ref{TimeMf}(c),
$I_{Q,k}(t)$ displays a rapid decay for a duration that is much shorter than the
mixed case observed in Fig.~\ref{TimeMf}(b).
Then the underlying chaotic dynamics causes the initial decay to terminate, 
followed by a random oscillation around a certain value with tiny fluctuations,
regardless of the initial states.   
As the eigenstates of fully chaotic systems are quite sensitive to the variation of
system's control parameters \cite{Peres1984}, the Husimi functions of them 
could explore the entire phase space in very short time. 
This explains why $I_{Q,k}(t)$ exhibits a rapid initial decay 
and why its long-time behavior has tiny fluctuations, independent of the initial states. 
Moreover, since the initial spreading rate of the Husimi functions depends on where
they are in the phase space and different initial states 
are supported by different phase space regions,
the initial state dependence of the decay behavior in $I_{Q,k}(t)$ is 
clearly visible.

More insights into the impact of quantum chaos on the 
correlation between $\theta$ and $\phi$ can be extracted by
considering the initial state averaged mutual information,
\be \label{AvgMf}
  \la I_Q\ra(t)=\frac{1}{\mathcal{D}}\sum_{k=1}^\mathcal{D} I_{Q,k}(t),  
\ee
where $\mathcal{D}$ is the dimension of the Hilbert space.
The definition of $\la I_{Q}\ra(t)$ implies that it quantifies how the 
mutual information of the whole spectrum reacts to the presence of chaos.
In Fig.~\ref{TimeMf}(d), we plot the variation of $\la I_Q\ra(t)$ with time
for several $\kappa_f$ values.
For the regular case, we see that $\la I_Q\ra(t)$ decreases with time 
and slowly saturates to a value that is varied with $\kappa_f$, 
as expected from Figs.~\ref{TimeMf}(a) and \ref{TimeMf}(b).
On the other hand, in the fully chaotic regime, $\la I_Q\ra(t)$ decays
rapidly and saturates at very short time scale. 
Moreover, the saturation value of $\la I_Q\ra(t)$ 
is independent of the $\kappa_f$ value and 
much smaller as compared to the regular case.

These observed features of $\la I_Q\ra(t)$ imply that 
both the short- and long-time behaviors of $\la I_Q\ra(t)$
can be used to detect the presence of quantum chaos. 
To see this, let us first discuss how to manifest the quantum chaos 
in initial decay behavior of $\la I_Q\ra(t)$. 
By performing a best-fit analysis to our numerical results, we find that
the initial decay of $\la I_Q\ra(t)$ can be well described by a power-law of the form
$\la I_Q\ra(t)\propto t^{-\zeta(\kappa_f)}$ for $0<t\lesssim7$ with
$\kappa_f$-dependent exponent $\zeta(\kappa_f)$, confirmed by the 
blue dot-dashed lines in Fig.~\ref{TimeMf}(d).
The dependence of $\zeta(\kappa_f)$ on $\kappa_f$ 
means that it can be employed as a probe of quantum chaos.
This is verified in Fig.~\ref{TimeMf}(e), where we demonstrate 
how $\zeta(\kappa_f)$ varies as a function of $\kappa_f$ for different system sizes.
One can see that $\zeta(\kappa_f)$ clearly shows a crossover from
$\zeta(\kappa_f)\simeq 0.1$ in regular phase ($\kappa_f\lesssim2$)
to $\zeta(\kappa_f)\simeq0.3$ in strong chaotic regime 
($\kappa_f\gtrsim4$), irrespective of the system size.
In particular, the onset of chaos is signified by the rapid 
growth in $\zeta(\kappa_f)$ around $\kappa_f\sim2$.
It is worth pointing out that the upturn in $\zeta(\kappa_f)$
with increasing $\kappa_f$ coincides with the one exhibited by 
$\widetilde{\la r\ra}$ in Fig.~\ref{QCchaos}, 
confirming the ability of $\zeta(\kappa_f)$ 
to diagnose the onset of chaos. 

To study how quantum chaos manifests itself in the long-time behavior of $\la I_Q\ra(t)$,
we focus on the long-time average of $\la I_Q\ra(t)$, defined as 
\be \label{TavgMf}
  \overline{\la I_Q\ra}=\lim_{T\to\infty}\frac{1}{T}\int_{t_s}^{t_s+T}\la I_Q\ra(t) dt,
\ee  
where $t_s$ is much larger than the initial time scale.
In our numerical calculation, we take $t_s=300$ and $T=10^3$.
We have checked that further increasing the values of $t_s$ and $T$ 
does not change our main conclusions. 

The behavior of $\la I_Q\ra(t)$ in Fig.~\ref{TimeMf}(d) suggests that
$\overline{\la I_Q\ra}$ will exhibit a significant decrease due to the onset of chaos,
indicating its usefulness for probing quantum chaos. 
This is confirmed in Fig.~\ref{TimeMf}(f), where we plot
$\overline{\la I_Q\ra}$ as a function of $\kappa_f$ for different system sizes.
We see that $\overline{\la I_Q\ra}$ increases slowly with $\kappa_f$ in regular phase,
but it suddely decreases to small values once 
$\kappa_f\gtrsim 2$, due to the presence of chaos. 
Moreover, in the chaotic regime with $\kappa_f>4$,
$\overline{\la I_Q\ra}$ is almost independent of 
the system size and the value of $\kappa_f$.
In particular, the onset of chaos in $\overline{\la I_Q\ra}$ around $\kappa_f\simeq 2$
is in good agreement with the ones revealed by $\zeta(\kappa_f)$ and $\widetilde{\la r\ra}$. 
This further verifies that $\overline{\la I_Q\ra}$ 
can be served as an indicator of quantum chaos.

Above analyses demonstrate that the change in short- and long-time 
properties of $\la I_{Q}\ra(t)$ with $\kappa_f$ captures the transition to chaos quite well. 
However, a comprehensive understanding of chaotic signatures in the dynamics of phase space
mutual information also requires us to investigate how 
$I_{Q,k}(t)$ fluctuates with initial states as $\kappa_f$ increases.
To this end, we consider the probability distribution of 
the quantity $\mathcal{I}_k(t)=[I_{Q,k}(t)-\la I_Q\ra(t)]/\la I_Q\ra(t)$ at different times,
\be \label{PtMf}
  P_t(\mathcal{I})=\mathbb{E}_{|\alpha_k^{(i)}\ra}[\delta(\mathcal{I}-\mathcal{I}_k(t))].
\ee
Here, $\mathbb{E}(\cdot)$ denotes the average with respect to 
the eigenstates $\{|\alpha_k^{(i)}\ra\}$ of initial Hamiltonian and 
$\la I_Q\ra(t)$ is the initial state averaged mutual information in (\ref{AvgMf}).
The definition of $\mathcal{I}_k(t)$ indicates that 
$\overline{\mathcal{I}}=\int \mathcal{I}_k(t)P_t(\mathcal{I})d\mathcal{I}\equiv0$,
regardless of the time.
Hence, $P_t(\mathcal{I})$ reflects the relative oscillations of $I_{Q,k}(t)$
with respect to $\la I_Q\ra(t)$.
From the results in Fig.~\ref{TimeMf}, one can expect that 
the presence of chaos would lead to a significant change in the width of $P_t(\mathcal{I})$. 

\begin{figure}
  \includegraphics[width=\textwidth]{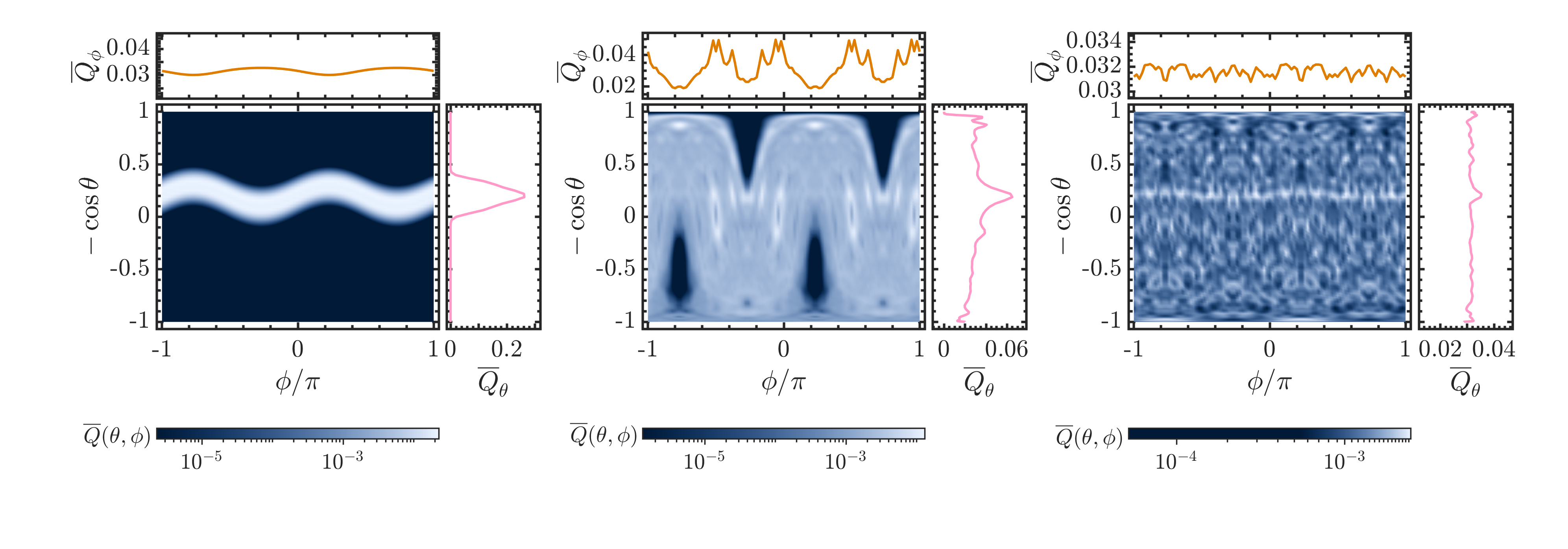}
  \caption{Husimi function of the long-time averaged state, $\overline{Q}(\theta,\phi)$
  in (\ref{LTavHsf}), and associated marginal distributions, $\overline{Q}_\phi$ and
  $\overline{Q}_\theta$, for the initial state $|\alpha_k^{(i)}\ra\ (\alpha_k^{(i)}=-2.3299)$
  with $\kappa_f=0.4$ (left panel), $\kappa_f=2.7$ (middle panel), and $\kappa_f=7$ (right panel).
  Other parameters: $\kappa_i=0.1$, $p=7\pi/13$, and the system size $N=1000$.}
  \label{LongTHsf}
 \end{figure}

In Figs.~\ref{PdfWd}(a)-\ref{PdfWd}(c), we show how $P_t(\mathcal{I})$ varies with 
increasing time for several $\kappa_f$ values.
We see that the behavior of $P_t(\mathcal{I})$ in regular regime is distinct from 
the case of chaotic phase, as illustrated in Figs.~\ref{PdfWd}(a) and \ref{PdfWd}(c).
In particular, we find that the width of $P_t(\mathcal{I})$ is clearly 
decreased with increasing $\kappa_f$ at late time.
To quantitatively characterize this feature, we consider 
the standard deviation of $P_t(\mathcal{I})$, 
which measures the deviation of $\mathcal{I}$ 
from its average $\overline{\mathcal{I}}=0$ and is given by
\be \label{SgmP}
  \Sigma_\mathcal{I}(t)=\left[\int \mathcal{I}^2P_t(\mathcal{I})d\mathcal{I}\right]^{1/2}.
\ee
Figure \ref{PdfWd}(d) plots the evolution of $\Sigma_\mathcal{I}(t)$
as a function of $t$ for several $\kappa_f$ values.
The decrease of $\Sigma_\mathcal{I}(t)$ for $t\gtrsim10$ 
with increasing $\kappa_f$ is clearly visible.
This feature coincides with what we observe in the behavior of 
$P_t(\mathcal{I})$ in Figs.~\ref{PdfWd}(a)-\ref{PdfWd}(c),
enabling us to use the late time $\Sigma_\mathcal{I}(t)$ 
as a witness of quantum chaos.
To see this, we show how
$\Sigma_\mathcal{I}(t)$ at $t=t^\ast$ varies as a function of $\kappa_f$ for
different values of $t^\ast$ and system sizes in Fig.~\ref{PdfWd}(e).
Obviously, the presence of chaos is captured by the sudden decrease behavior, 
which is enhanced by increasing $t^\ast$, in $\Sigma_\mathcal{I}(t^\ast)$.
We find that $\Sigma_\mathcal{I}(t^\ast)$ shows only little 
dependence on the values of $t^\ast$ and $N$.
However, in fully chaotic regime, $\Sigma_\mathcal{I}(t^\ast)$ 
decreases with increasing $N$ and is independent of $t^\ast$.
A further detailed finite-size scaling analysis unveils that 
$\Sigma_\mathcal{I}(t^\ast)$ scales as
$\Sigma_\mathcal{I}(t^\ast)\sim N^{-\nu}$ with $\nu\simeq0.4$
for $\kappa_f\geq 5$, as seen in the inset of Fig.~\ref{PdfWd}(e).
We have also checked that the exponent $\nu$ keeps almost 
unchanged with the choice of $t^\ast$ as long as $t^\ast>150$. 
Hence, $\Sigma_\mathcal{I}(t^\ast)$ with $t^\ast>150$ 
is useful for us to explore the dynamical signatures of quantum chaos.

The presence of chaos not only affects the behavior of late time $\Sigma_\mathcal{I}(t)$,
but also leaves an imprint on the long-time averaged $\Sigma_\mathcal{I}(t)$, 
\be \label{TavSgm}
  \overline{\Sigma_\mathcal{I}}=
  \lim_{T\to\infty}\frac{1}{T}\int_0^T \Sigma_\mathcal{I}(t)dt.
\ee
To numerically calculate $\overline{\Sigma_\mathcal{I}}$, 
the evolution time $T$ should be sufficiently large.  
In our study, we take $T=10^4$.
A careful check has verified that further increasing $T$ does not change our main results.
 
In Fig.~\ref{PdfWd}(f), we show how $\overline{\Sigma_\mathcal{I}}$ 
varies with increasing $\kappa_f$ for different system sizes. 
We see that $\overline{\Sigma_\mathcal{I}}$ is almost independent of 
the system size $N$ and decreases as $\kappa_f$ increases in the 
regular regime with $\kappa_f\lesssim2$.
Then, it exhibits a rapid drop around $\kappa_f\simeq2$, 
indicating the onset of chaos.
Beyond the transition point, $\overline{\Sigma_\mathcal{I}}$ 
decreases slowly and saturates to a small value
$\overline{\Sigma_\mathcal{I}}_s$ when $\kappa_f\gtrsim5$. 
Moreover, a finite-size scaling analysis reveals that 
$\overline{\Sigma_\mathcal{I}}_s\sim N^{-\eta}$ with $\eta\simeq0.4$, 
as demonstrated in the inset of Fig.~\ref{PdfWd}(f).
Here, it is worth noting that the scaling exponent $\eta$ coincides 
with the ones obtained from $\Sigma_\mathcal{I}(t^\ast)$.

The preceding findings established that the dynamics of the
phase space mutual information is useful for exploring
the signatures of quantum chaos.  
To further verify the capability of 
phase space mutual information for characterizing the quantum chaos,
it is also necessary for us to investigate whether the 
phase space correlation in the long-time averaged state 
can also be used to capture the presence of quantum chaos.

\subsection*{Phase space mutual information of long-time averaged state}

We now turn to analyze how to capture the signatures of quantum chaos 
through the phase space structure of the long-time averaged state,
\be
  \overline{\rho}_k=\lim_{T\to\infty}\frac{1}{T}\int_0^T\rho_tdt,
\ee 
where $\rho_t=U^t_F(\kappa_f)\rho_iU^{\dag t}_F(\kappa_f)$ 
with $\rho_i=|\alpha_k^{(i)}\ra\la\alpha_k^{(i)}|$ being the $k$th eigenstate of $H_i$.
As the spectrum of $H_f$ has no degeneracy for our considered case, 
it is straightforward to find that $\overline{\rho}_k$ can be explicitly calculated as
\be
  \overline{\rho}_k=\sum_np_{n}|\alpha_n^{(f)}\ra\la\alpha_n^{(f)}|,
\ee
where $p_n=|\la\alpha_k^{(i)}|\alpha_n^{(f)}\ra|^2$ is the overlap between 
the initial state and the $n$th eigenstate of $H_f$ and satisfies $\sum_np_n=1$.
The Husimi function of $\overline{\rho}_k$ is thus given by
\be \label{LTavHsf}
  \overline{Q}(\theta,\phi)=\mathrm{tr}(\overline{\rho}_k\rho_c)
       =\sum_np_nQ_n,
\ee
with $Q_n=|\la\alpha_n^{(f)}|\theta,\phi\ra|^2$ being the 
Husimi function of the $n$th eigenstate of $H_f$.

The variation of $\overline{Q}(\theta,\phi)$ and its marginal distributions
with increasing $\kappa_f$ for a certain initial state are shown in Fig.~\ref{LongTHsf}. 
For the regular case, due to the initial state being highly localized 
in the eigenstates of $H_f$, $\overline{Q}(\theta,\phi)$ 
is localized in the phase space, as seen in the left panel of Fig.~\ref{LongTHsf}.
However, the degree of localization of $\overline{Q}(\theta,\phi)$ 
exhibits remarkable asymmetry.
Specifically, the marginal distribution along $\theta$ is narrow and localized, while
the mariginal along $\phi$ is almost uniform.
This indicates that the variable $\theta$ is strongly correlated with $\phi$,
suggesting large phase space mutual information of $\overline{\rho}_k$ 
in the regular regime.  
The onset of chaos leads to $\overline{Q}(\theta,\phi)$ spreading widely  
in phase space, as shown in the middle panel of Fig.~\ref{LongTHsf}.
Moreover, the marginals of $\overline{Q}(\theta,\phi)$
tend towards a uniform distribution along $\theta$ and $\phi$, respectively.
In the fully chaotic regime, as observed in the right panel of Fig.~\ref{LongTHsf},
both $\overline{Q}(\theta,\phi)$ and its marginals are uniformly distributed 
in their respective spaces.
As a result, the phase space mutual information of $\overline{\rho}_k$ will
be small in the strong chaotic regime.
It is noteworthy that $\overline{\rho}_k$ still keeps certain 
information about the initial state even
for the strong chaotic regime, as indicated by high density
around $-\cos\theta\simeq0.2$ in 
$\overline{Q}(\theta,\phi)$ and $\overline{Q}_\theta$ 
in the right panel of Fig.~\ref{LongTHsf}.

 \begin{figure}
  \includegraphics[width=\textwidth]{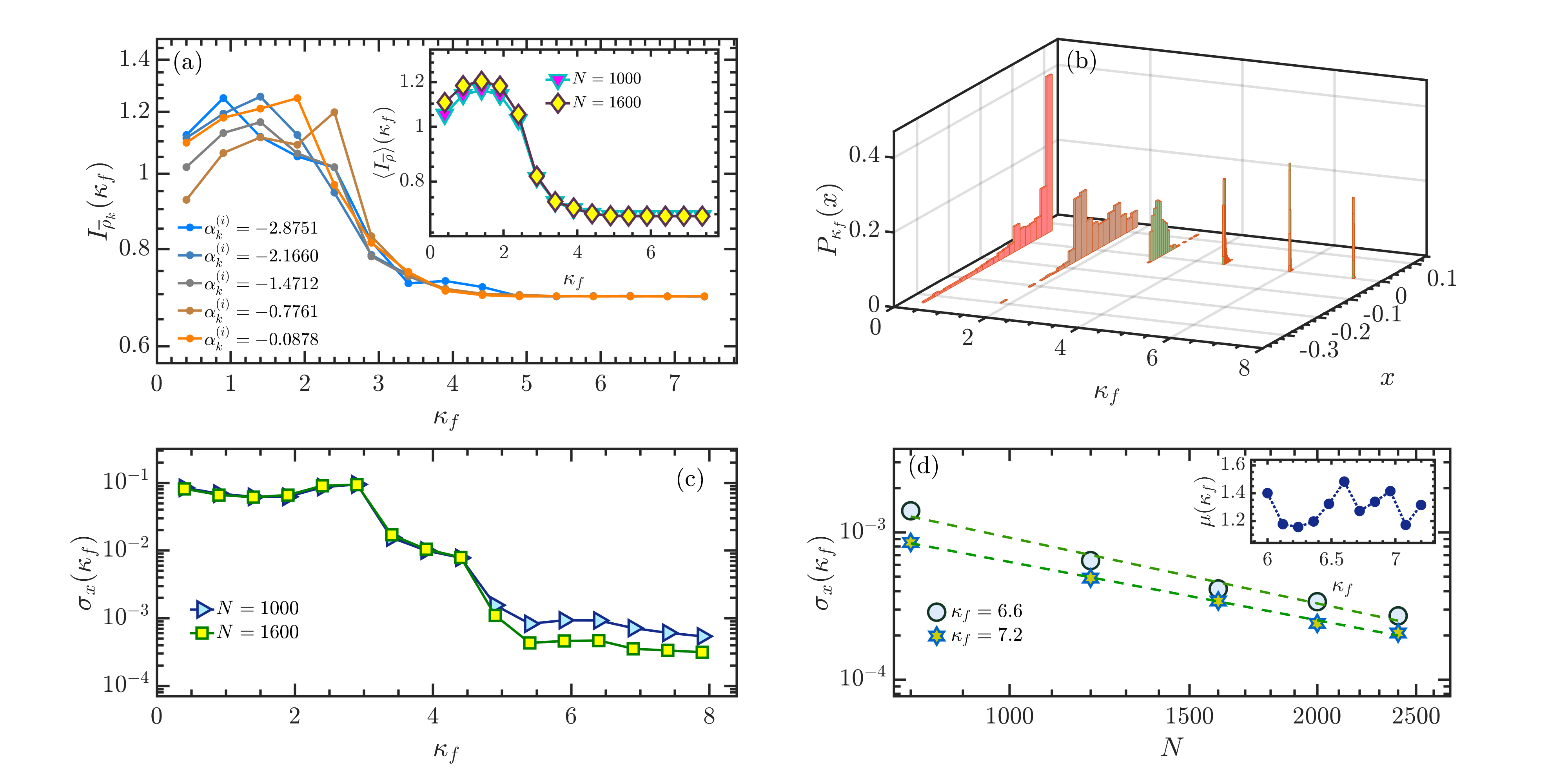}
  \caption{(a): Phase space mutual information of $\overline{\rho}_k$,
  $I_{\overline{\rho}_k}(\kappa_f)$ in Eq.~(\ref{TvgSMf}), as a function of $\kappa_f$
  for several initial states with system size $N=1000$.
  The inset plots the initial state averaged $I_{\overline{\rho}_k}(\kappa_f)$, 
  $\la I_{\overline{\rho}}\ra(\kappa_f)$ in Eq.~(\ref{AvgLTMf}), 
  as a function of $\kappa_f$ for different system sizes.
  (b) Variation of the probability distribution $P_{\kappa_f}(x)$ in Eq.~(\ref{Pdfx})
  with increasing $\kappa_f$ for the system size $N=1000$.   
  (c) Variance of $P_{\kappa_f}(x)$, $\sigma_x(\kappa_f)$ in Eq.~(\ref{Sgmx}) as 
  a function of $\kappa_f$ for different system sizes.
  (d) Log-log plot of $\sigma_x(\kappa_f)$ as a function of system size $N$
  for different $\kappa_f$ values. 
  The dashed lines indicate the power law scaling of the form 
  $\sigma_x(\kappa_f)\sim N^{-\mu(\kappa_f)}$, with
  exponent $\mu(\kappa_f)$ depending on $\kappa_f$.
  The inset shows the variation of $\mu(\kappa_f)$ as a function of $\kappa_f$.
  Other parameters: $\kappa_i=0.1$, $p=7\pi/13$.}
  \label{LongTMf}
 \end{figure}

These results imply that the transition from integrability to chaos
can strongly affect the correlation behavior 
between $\theta$ and $\phi$ in the state $\overline{\rho}_k$,
allowing us to detect the presence of chaos by means of its phase space
mutual information,
\be \label{TvgSMf}
  I_{\overline{\rho}_k}(\kappa_f)=S_{\overline{Q}}^\theta(\kappa_f)
      +S_{\overline{Q}}^\phi(\kappa_f) -S_{\overline{Q}}(\kappa_f).
\ee
Here, $S_{\overline{Q}}(\kappa_f)$ and 
$S_{\overline{Q}}^a(\kappa_f)\ (a=\theta,\phi)$ 
denote the Shannon entropies of $\overline{Q}$ and marginals $\overline{Q}_a$, respectively.
The variation of $I_{\overline{\rho}_k}(\kappa_f)$ as a function of $\kappa_f$ for
several initial states are plotted in Fig.~\ref{LongTMf}(a). 
We first observe that $I_{\overline{\rho}_k}(\kappa_f)$ exhibits an abrupt drop
near $\kappa_f\simeq2.5$, regardless of the initial state.
This signifies the transition to chaos in the underlying dynamics and
confirms the validity of using $I_{\overline{\rho}_k}(\kappa_f)$ 
as a detector of quantum chaos. 
Moreover, we also see that $I_{\overline{\rho}_k}(\kappa_f)$ remains
around $0.7$ as $\kappa_f$ increases and is independent 
of the choice of initial state in the fully chaotic regime with $\kappa_f\gtrsim5$. 
This is in striking contrast to the case of the regular regime ($\kappa_f\lesssim 2$),
where $I_{\overline{\rho}_k}(\kappa_f)$ grows slowly with increasing $\kappa_f$
and, particularly, fluctuates strongly with respect to the initial state.

The pronounced fluctuations in the behavior of 
$I_{\overline{\rho}_k}(\kappa_f)$ implies that 
a more reliable indicator of quantum chaos is the
initial state average of $I_{\overline{\rho}_k}(\kappa_f)$,
\be \label{AvgLTMf}
  \la I_{\overline{\rho}}\ra(\kappa_f)=\frac{1}{\mathcal{D}}
     \sum_{k=1}^\mathcal{D}I_{\overline{\rho}_k}(\kappa_f),
\ee
with $\mathcal{D}$ being the dimension of the Hilbert space.
The results of Eq.~(\ref{AvgLTMf}) for different systems are 
demonstrated in the inset of Fig.~\ref{LongTMf}(a).
We first note the similarity between the behaviors of 
$\la I_{\overline{\rho}}\ra(\kappa_f)$ and 
$\overline{\la I_Q\ra}$ in Fig.~\ref{TimeMf}(f). 
The onset of chaos is therefore identified by the rapid decrease around $\kappa_f\simeq2.5$
in $\la I_{\overline{\rho}}\ra(\kappa_f)$, irrespective of the system size $N$.
It is also clear that the fully chaotic regime is characterized by 
$\la I_{\overline{\rho}}\ra(\kappa_f)\approx0.7$, 
which is independent of $N$ and $\kappa_f$.
However, the underlying regularity causes $\la I_{\overline{\rho}}\ra(\kappa_f)$
to increase with increasing $\kappa_f$ and/or the system size.
These features reflect the difference between the regular and chaotic dynamics.

To uncover the impact of quantum chaos on the degree of fluctuations 
of $\la I_{\overline{\rho}_k}\ra(\kappa_f)$ with respect to initial states, 
we consider the quantity
$x(\kappa_f)=[I_{\overline{\rho}_k}(\kappa_f)-\la I_{\overline{\rho}}\ra(\kappa_f)]/
\la I_{\overline{\rho}}\ra(\kappa_f)$ and focus on its probability distribution
\be \label{Pdfx}
  P_{\kappa_f}(x)=\mathbb{E}_{|\alpha_k^{(i)}\ra}[\delta(x-x(\kappa_f))],
\ee
with $\mathbb{E}_{|\alpha_k^{(i)}\ra}(\cdot)$ denoting the average of the initial states.
In Fig.~\ref{LongTMf}(b), we plot $P_{\kappa_f}(x)$ for several $\kappa_f$ values.
As the Husimi functions of initial states in the regular regime 
are distributed over the Kolmogorov-Arnold-Moser tori, 
which have different sizes in phase space,
the mutual information $\la I_{\overline{\rho}}\ra(\kappa_f)$ can vary over a wide range.
This results in the large width of $P_{\kappa_f}(x)$ for small values of $\kappa_f$.
On the other hand, the chaotic dynamics allows the Husimi function of 
an arbitrary initial state to distribute over the whole phase space.
The value of $\la I_{\overline{\rho}}\ra(\kappa_f)$ is therefore 
almost independent of the initial state, 
leading $P_{\kappa_f}(x)$ to distribute over a 
very limited range of $x$ at larger values of $\kappa_f$.

The noticeable change in the width of $P_{\kappa_f}(x)$ with 
increasing the degree of chaos can be quantitatively characterized by the
standard deviation of $P_{\kappa_f}(x)$,
\be \label{Sgmx}
  \sigma_x(\kappa_f)=\left[\int dx x^2P_{\kappa_f}(x)\right]^{1/2}.
\ee
Here, $\la x\ra=\int dx xP_{\kappa_f}(x)\equiv0$ has been employed.
The variation of $\sigma_x(\kappa_f)$ as a function of $\kappa_f$ for different 
system sizes are shown in Fig.~\ref{LongTMf}(c).
One can see that $\sigma_x(\kappa_f)$ changes slowly in the 
regular regime ($\kappa_f\lesssim2.5$) and independent of the system size.
Then, the onset of chaos causes $\sigma_x(\kappa_f)$ 
to decrease significantly, regardless of the system size. 
The value of $\sigma_x(\kappa_f)$ finally decreases to vanishingly small values
that are almost unchanged as $\kappa_f$ varies and decreases with increasing $N$,  
in the strongly chaotic regime ($\kappa_f\gtrsim5.5$).
Moreover, by performing a finite-size scaling analysis of $\sigma_x(\kappa_f)$ 
in the fully chaotic regime, we find that it follows a power law scaling of the form
$\sigma_x(\kappa_f)\sim N^{-\mu(\kappa_f)}$ for $\kappa_f>5.5$,
see the main panel of Fig.~\ref{LongTMf}(d). 
The dependence of the exponent $\mu(\kappa_f)$ on $\kappa_f$ is displayed in the
inset of Fig.~\ref{LongTMf}(d), where we see that it
oscillates around $\overline{\mu}(\kappa_f)\approx1.3$ as $\kappa_f$ increases.

\section{Conclusions} \label{Fourth}

In this work, we have carried out a detailed investigation of the signatures of
quantum chaos by means of phase space mutual information 
in the kicked-top model, a prototypical model 
for studying of quantum chaos \cite{Haake2019}.
As a measure of the statistical correlation between phase space variables,
the phase space mutual information allows us to analyze how the chaotic dynamics  
affects the internal correlations among variables within the phase space 
representation of a quantum state. 
By employing the conventional sudden quench protocol and the Husimi function, 
we have explored how to identify
the signatures of quantum chaos through the behaviors of time-evolved 
and long-time averaged phase space mutual information.

We have found that the time evolution of the phase space mutual information
undergoes a dramatic change as the transition from regularity to chaos occurs.
Specifically, the phase space mutual information oscillates strongly and decreases slowly
as time increases in the regular regime, while it rapidly saturates to a value 
with tiny fluctuations in the chaotic regime.
Moreover, the behavior of phase space mutual information 
in the regular regime depends strongly on the choice of initial state. 
However, the presence of chaos causes the phase space mutual information
to evolve in a similar way for different initial states.
To quantitatively characterize these features, we have further 
examined the time dependence of the 
initial-state-averaged phase space mutual information 
$\la I_Q\ra(t)$ in Eq.~(\ref{AvgMf}), and the probability distribution of 
the rescaled phase space mutual information over the initial states, 
denoted by $P_t(\mathcal{I})$ in Eq.~(\ref{PtMf}).
We have shown that both the short-time decay rate and the long-time averaged value
of $\la I_Q\ra(t)$, as well as the variance of $P_t(\mathcal{I})$,
depend sensitively on whether the underlying dynamics is regular or chaotic.
This in turn allows us to use them as sensitive probes of quantum chaos. 
We have finally scrutinized how the onset of chaos gets reflected in the 
behavior of phase space mutual information of the long-time averaged state,
$I_{\overline{\rho}_k}(\kappa_f)$ in Eq.~(\ref{AvgLTMf}). 
As was done for the time-evolved state, we have performed a detailed exploration
of the feature of the average and fluctuations of
$I_{\overline{\rho}_k}(\kappa_f)$ over the initial states.
Our results show that the crossover from integrability to chaos
results in a remarkable drop in the behavior of these quantities,
suggesting their usefulness for detecting quantum chaos.

This work opens a route that complements existing approaches 
for studying the signatures of quantum chaos. 
Our findings indicate that the phase space mutual information not only 
sharpens our understanding of chaotic phenomena in quantum systems 
but also enables us to faithfully capture the presence of quantum chaos.
However, an extension of the present study to other chaotic systems, 
particularly those without well-defined classical counterparts, 
is still required. 
We leave this systematic investigation for future research.
Another interesting future direction is to explore whether the behavior of phase 
space mutual information in the chaotic regime can 
be explained analytically by random matrix theory \cite{Mehta2004,Livan2018}.
We finally hope that our work could inspire more theoretical and 
experimental efforts to use mutual information for the study of quantum chaos.

\acknowledgments

This work was support by the Slovenian Research and Innovation Agency (ARIS) 
under Grants No.~J1-4378 and No.~P1-0306.

\bibliography{ChDy}

\end{document}